\documentclass[11pt,a4paper]{article}
\usepackage[margin=26mm,top=24mm,bottom=25mm,headheight=15pt,headsep=6mm,footskip=12mm]{geometry}
\usepackage[T1]{fontenc}
\usepackage[utf8]{inputenc}
\usepackage{lmodern,amsmath,amssymb,mathpazo,microtype,graphicx,xcolor,caption,xurl}

\usepackage{fancyhdr,titlesec,setspace,placeins}
\usepackage[sort,compress]{cite}
\usepackage[hypertexnames=false,bookmarksnumbered=true]{hyperref}
\definecolor{linkblue}{HTML}{164E6B}
\definecolor{muted}{HTML}{495462}
\hypersetup{colorlinks=true,allcolors=linkblue,pdfauthor={Yu-Dai Tsai},
  pdftitle={Constraints on the Radial Distribution of Dark Matter from Gaia DR4 Asteroid Orbits}}
\titleformat{\section}{\bfseries\fontsize{14}{16.5}\selectfont}{\thesection}{.65em}{}
\titleformat{\subsection}{\normalsize\bfseries}{\thesubsection}{.65em}{}
\titlespacing*{\section}{0pt}{14pt plus 3pt minus 3pt}{5pt}
\titlespacing*{\subsection}{0pt}{9pt plus 2pt minus 2pt}{3pt}
\newcommand{\rhou}{10^{-15}\,\mathrm{kg\,m^{-3}}}
\newcommand{\kgm}{\mathrm{kg\,m^{-3}}}
\newcommand{\au}{\mathrm{au}}
\newcommand{\rhoGal}{\bar{\rho}_{\rm DM}}
\newcommand{\rhoGalValue}{0.3\,\mathrm{GeV}\,c^{-2}\,\mathrm{cm}^{-3}}
\newcommand{\rhoGalSI}{5.35\times10^{-22}\,\kgm}
\newcommand{\uniformRatio}{1.66\times10^{7}}
\newcommand{\radialRatio}{1.97\times10^{7}}
\begin{document}
\thispagestyle{plain}
\begingroup
\setlength{\parindent}{0pt}
\setlength{\parskip}{0pt}
\setstretch{1}
{\small\itshape Sky Net\hfill \par}
\vspace{3pt}\hrule height .45pt
\vspace{17pt}
{\raggedright\fontsize{20}{24}\selectfont\bfseries
Constraints on the Radial Distribution of\\
Dark Matter from Gaia DR4 Asteroid Orbits\par}
\vspace{12pt}
{\large\bfseries Yu-Dai Tsai\textsuperscript{\normalfont\small\itshape a,b}\par}
\vspace{5pt}
{\small\itshape
\textsuperscript{a}School of Mathematical and Physical Sciences, University of Sheffield,\\
\hspace*{.8em}Sheffield S3 7RH, United Kingdom\par
\vspace{2pt}
\textsuperscript{b}The University of Manchester, Manchester M13 9PL, United Kingdom\par}
\vspace{5pt}
{\small\textit{E-mail:} \href{mailto:y.tsai@sheffield.ac.uk}{y.tsai@sheffield.ac.uk},
\href{mailto:yt444@cornell.edu}{yt444@cornell.edu},
\href{mailto:yudaitsai.academic@gmail.com}{yudaitsai.academic@gmail.com}\par}
\vspace{1pt}
{\footnotesize\textit{ORCID:} \href{https://orcid.org/0000-0002-5763-5758}{0000-0002-5763-5758}\par}
\endgroup

\vspace{3pt}
\begin{abstract}
\noindent
We use 79,363 transits of 1,777 asteroids observed by Gaia to constrain the radial distribution of dark matter (DM). For a uniform density, our nominal one-sided $95\%$ upper limit is $8.90 \times 10^{-15}$ kg m$^{-3}$. This is $1.66 \times 10^{7}$ times the mean DM density in the solar neighborhood commonly assumed in direct detection experiments, $\bar{\rho}_{\mathrm{DM}} = 0.3$ GeV $c^{-2}$ cm$^{-3}$. The region between 1.5 and 3.5 astronomical units (au) accounts for $97.3\%$ of the response to a uniform density. Allowing the density to vary with radius, we constrain its volume-weighted average in a Gaussian window. For a standard deviation of 0.25 au, the simultaneous $95\%$ upper limit is most stringent near 2.41 au, where it reaches $10.52 \times 10^{-15}$ kg m$^{-3}$, or $1.97 \times 10^{7} \bar{\rho}_{\mathrm{DM}}$. How much does the radial distribution matter? Placing a fixed mass in the innermost and outermost of 16 equal-width shells can reduce the astrometric signal to $30\%$ of that for a uniform belt. Following the same asteroids over longer intervals and at different orbital phases helps distinguish the displacement due to DM from a small change in the initial orbit. For 787 asteroids, spreading the same number of transits over 5.49 years instead of three reduces the formal uncertainty by a median factor of 7.27.  Our constraints cover a new regime of radii and provide a roadmap to ultimately discover dark matter, gravitationally, in the solar system. 
\end{abstract}

\setcounter{secnumdepth}{3}
\clubpenalty=10000
\widowpenalty=10000
\displaywidowpenalty=10000
\section{Weighing matter along an asteroid orbit}

Where in the Solar System can we probe the density of dark matter (DM) with an asteroid? To illustrate the idea, let us first consider an elementary Newtonian argument. Suppose that the DM is confined to a thin spherical shell centered on the Sun, between the orbits of Mars and Jupiter. The shell exerts no force on Mars. From the orbit of Saturn, on the other hand, one would infer the same gravitational attraction as if all the mass of the shell were at the Sun. An asteroid crossing the shell experiences both regimes in the course of a single revolution.

Let $M_{\rm DM}(<r)$ denote the DM mass enclosed within a heliocentric distance $r$. For a spherically symmetric distribution, the radial acceleration due to the Sun and the DM is $-\mu_{\rm eff}(r)/r^2$, where
\begin{equation}
 \mu_{\rm eff}(r)=GM_\odot+G M_{\rm DM}(<r).
 \label{eq:mu_eff}
\end{equation}
Denoting the perihelion and aphelion distances by $r_{\rm p}$ and $r_{\rm a}$, respectively, we obtain
\begin{equation}
 \Delta\mu_{\rm eff}\equiv\mu_{\rm eff}(r_{\rm a})-\mu_{\rm eff}(r_{\rm p})
 =4\pi G\int_{r_{\rm p}}^{r_{\rm a}}r^2\rho_{\rm DM}(r)\,{\rm d}r .
 \label{eq:delta_mu}
\end{equation}
Thus $\Delta\mu_{\rm eff}/G$ is the mass in the entire spherical shell between the two radii, including matter outside the orbital plane. For this asteroid alone, matter interior to perihelion is degenerate with a change in $GM_\odot$ at Newtonian order.

Consider now two shells of equal mass. Place one just outside perihelion and the other just inside aphelion. Both give the same $\Delta\mu_{\rm eff}$ in Eq.~\eqref{eq:delta_mu}. The first attracts the asteroid throughout nearly the entire orbit, whereas the second attracts it only near aphelion. The angular positions measured at different orbital phases can therefore help us distinguish the two distributions.

Let us now take the DM density $\rho$ to be constant from the Sun out to the asteroid's aphelion. The enclosed mass grows as $r^3$. From Eq.~\eqref{eq:mu_eff}, the additional force on an asteroid of mass $m_{\rm A}$ is therefore
\begin{equation}
 M_{\rm DM}(<r)=\frac{4\pi}{3}\rho r^3,\qquad
 \frac{\mathbf F_{\rm DM}}{m_{\rm A}}
 =-\frac{G M_{\rm DM}(<r)}{r^2}\,\hat{\mathbf r}
 =-\frac{4\pi G\rho}{3}\,\mathbf r .
 \label{eq:uniformforce}
\end{equation}
For $\rho>0$ the force points toward the Sun and is strongest at aphelion, where the solar attraction is weakest. A change in $GM_\odot$ can reproduce this force at one radius but cannot do so over the entire eccentric orbit.

General relativity (GR) also changes the orbit, even in the absence of DM. The relativistic perihelion advance has been measured for asteroids, an early example being Icarus~\cite{shapiroicarus}. As in precision studies of Bennu~\cite{tsaiforce,farnocchiaBennu}, we include the solar Schwarzschild acceleration and the deflection of light by the Sun. For the additional force due to nonrelativistic DM with negligible pressure we retain the leading Newtonian term~\cite{gronsoleng}. Relativistic corrections coupling this perturbation to the solar field are suppressed by $GM_\odot/(rc^2)$ or $v^2/c^2$~\cite{willpn}. Across the main belt the former is below $7\times10^{-9}$, and the latter is less than twice the former for a bound Keplerian orbit~\cite{jplconstants}. The ordinary solar correction multiplies the much larger attraction of the Sun and must be retained.

Planetary ephemerides constrain additional matter through its effects on the motions of planets and spacecraft~\cite{frere,serenojetzer,pitjev,fienga}. In the nearly circular limit, the anomalous perihelion precession probes the local density of a smooth spherical distribution~\cite{khriplocal,iorio}. In earlier work, we used tracking of the OSIRIS-REx target Bennu to constrain the density near the Earth's orbit~\cite{tsairho}. Here we extend the analysis to asteroids that traverse the main belt.

As in the Bennu analysis, we compare our limits with the mean Galactic DM density in the solar neighborhood, $\rhoGal\equiv\rhoGalValue=\rhoGalSI$, commonly assumed in direct detection experiments~\cite{baxterHalo,pdgHalo}. The Sun and the asteroids share the bulk acceleration due to the Galactic halo. Only the variation of this field across their orbits affects their relative motion. We use $\rhoGal$ as a reference for the additional density around the Sun.

This work is part of \emph{Sky Net}, a program to probe fundamental physics with Solar System bodies. Asteroid tracking can also constrain fifth forces~\cite{tsaiast,tsaiforce}, and interplanetary ranging can probe oscillating fields~\cite{frerick}. A halo of ultralight DM bound to the Sun provides one motivation for considering a radially varying density~\cite{tsaisun,budkerhalo}. In this work we assume a static, spherically symmetric distribution and leave the radial dependence free within the resolution of the observations.

\section{How orbit fitting affects sensitivity}

Gaia measures the direction of the asteroid as seen from the moving spacecraft~\cite{gaia,gaiassodr3,fpr,tanga}. We use the same measurements to determine the orbit and to search for an additional acceleration~\cite{heesgaia}. Over a short arc, a small change in the initial velocity can mimic much of the displacement due to this acceleration. To lowest order in time, the former displacement grows linearly and the latter quadratically. Observations at widely separated epochs help distinguish them, particularly when they sample different orbital phases~\cite{desmarsarc}.

We use 79,363 transits of 1,777 asteroids from Gaia Data Release 4 (DR4)~\cite{gaia4,dr4,ssosource,archive,ssoval}. A transit is one passage across Gaia's focal plane. Each asteroid has at least 15 accepted transits spanning at least 900 days. For each orbit we fit the initial position and velocity, an acceleration due to thermal recoil (the Yarkovsky effect)~\cite{dziadura,farnocchiaA2} and the displacement of the center of light from the center of mass~\cite{fuentes}. We also allow for uncertainties in the gravitational field, the motion of the observer and the orientation of the reference frame.

\begin{figure}[tbp]
    \centering
    \includegraphics[width=\linewidth]{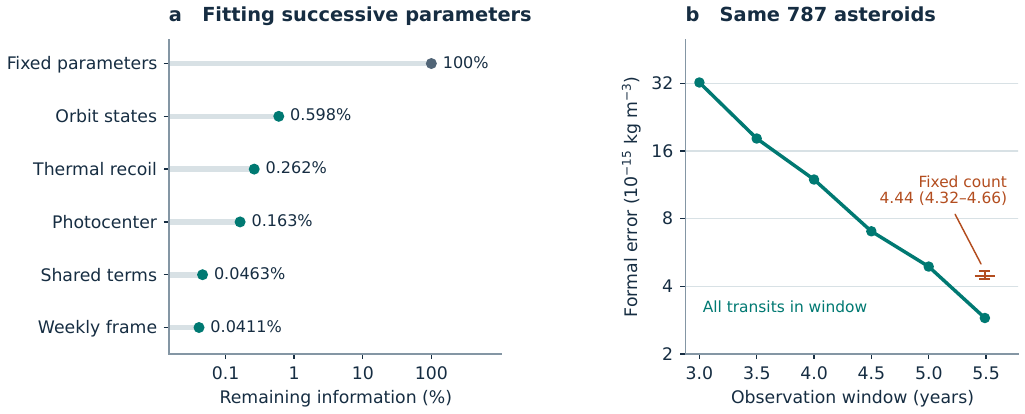}
    \caption{Sensitivity to a uniform DM density as we vary the orbital parameters and the observing period.
    \textbf{a}, For the 1,777 asteroids, each dot shows the fraction of the squared, uncertainty-weighted astrometric response that remains after the fit. We start with all parameters fixed (100\%) and allow one additional set to vary in each successive row. Fitting the initial positions and velocities leaves 0.598\% of the information. The full fit leaves 0.0411\%. The horizontal axis is logarithmic.
    \textbf{b}, Formal error on the density for 787 asteroids observed for at least 900 days in the first three years. The circles include all the transits up to each epoch. The orange mark at 5.49 years shows the median and full range for 24 selections of 22,477 transits. Each selection has the same number of transits per asteroid as the first three years. We calculate the changes in position about the orbit fitted to the full observing period. The errors use the assigned uncertainties before rescaling by the scatter of the residuals.}
    \label{fig:time}
\end{figure}

In Fig.~\ref{fig:time}a we show how much of the predicted displacement survives the orbit fit. For a fixed change in density, we divide each angular displacement by its uncertainty along the corresponding principal axis and sum the squares. We repeat this calculation after allowing each successive set of parameters to vary. The largest loss occurs when we fit the initial conditions. After the full fit, the formal uncertainty is 49.3 times larger than it would be if we knew all the other parameters exactly. This comparison uses the same observations and the same initial epochs throughout.

How much would we gain by observing the same objects for a longer period? We select the 787 asteroids that already satisfy the observation cuts in the first three years. The circles in Fig.~\ref{fig:time}b show the improvement as we include later observations. As the observing period increases, however, so does the number of measurements.

To separate these effects, we keep the number of transits of \emph{each} asteroid equal to its three-year count. For each asteroid we retain the first and last transits in the 5.49-year observing window and draw the remaining ones at random from the intervening epochs. In 24 such selections the median formal uncertainty is a factor of 7.27 smaller than for the first three years. A survey of the same duration could give a different improvement if it repeatedly observed the asteroids at similar orbital phases. The factor of 7.27 refers to the precision of the measurement. The upper limit also depends on the fitted density.

\section{A limit on uniform dark matter density}\label{sec:uniform}

We first fit the radial force in Eq.~\eqref{eq:uniformforce}, allowing $\rho$ to take either sign. From the full sample we find $\widehat\rho=(4.83\pm2.48)\times10^{-15}\,\kgm$, where the uncertainty is one standard error rescaled by the scatter of the residuals. The nominal two-sided probability for a fluctuation at least this large under the zero-density hypothesis is $p=0.051$. In view of the sensitivity to the force and error models, we find no compelling evidence for an additional component.

Attributing the entire allowed excess to DM and assuming no cancellation by other forces, we obtain the nominal one-sided 95\% upper limit
\begin{equation}
 \boxed{\rho_{\rm DM}<8.90\times10^{-15}\,\kgm=\uniformRatio\,\rhoGal}\quad\text{(uniform density).}
 \label{main:limit}
\end{equation}
For comparison, the median upper limit expected for zero density at the fitted noise level is $4.07\times10^{-15}\,\kgm=7.61\times10^6\,\rhoGal$. A positive fluctuation in the fitted density weakens the upper bound.

The limit depends on the positions accepted by Gaia and the weights we assign to them. We add an uncertainty of 0.5 milliarcseconds (mas) in quadrature to limit the weight of the most precise measurements. We have no independent calibration of this floor. Changing it from 0.5 mas to zero lowers the endpoint by 30\%, while increasing it to 2 mas raises the endpoint by 55\%. These shifts measure sensitivity to the weighting. They do not define a confidence interval for a systematic error.

For each asteroid we measure the component of the residuals along the displacement predicted for DM. In units of the fitted noise, this is the normalized score (Sec.~\ref{sec:scores}). At the adopted floor, 23 asteroids have scores above $+3$ or below $-3$, compared with about four expected under the Gaussian model. Allowing for correlations by asteroid and by observing week increases the standard error by 14\%. Removing the ten asteroids with the largest absolute scores and refitting the remaining orbits lowers the limit by 15\%. We retain all ten asteroids in Eq.~\eqref{main:limit} because we selected them after inspecting the residuals.

For Bennu, we obtained an upper limit of $3.3\times10^{-15}\,\kgm$, or about $6.2\times10^6\,\rhoGal$, near 1.1 au~\cite{tsairho}. The limit in Eq.~\eqref{main:limit} is 2.7 times as large. The two measurements probe different regions and use different prescriptions for the uncertainties. For Bennu we included three formal standard errors and an allowance for uncertainties in the force model. Planetary perihelion measurements reach still smaller density scales~\cite{pitjev,fienga}. The interest of the Gaia sample lies in its sensitivity to the distribution of matter \emph{within} the belt.

\section{Where the orbits are most sensitive}\label{sec:where}

\begin{figure}[tbp]
\centering\includegraphics[width=\linewidth]{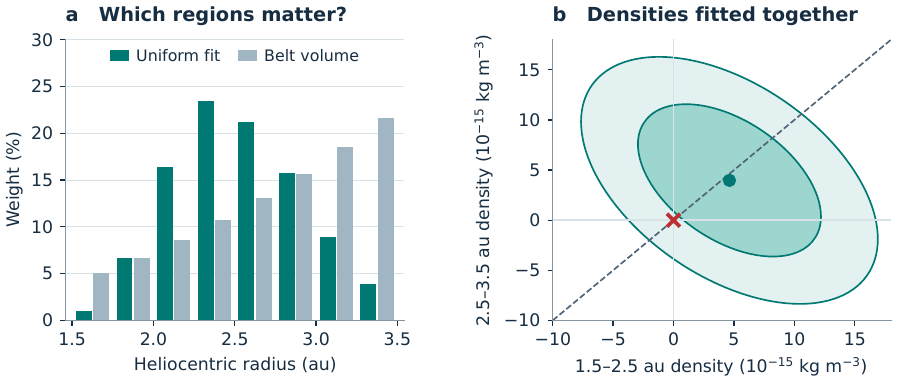}
\caption{Radial dependence of the astrometric response to a uniform DM density.
\textbf{a}, For each 0.25-au shell, the green bar gives its weight in the uniform-density fit and the gray bar gives its share of the belt volume. The green bars sum to 97.3\% because the two regions outside the belt also contribute to the fit.
\textbf{b}, The green dot gives the best fit. The inner and outer contours enclose the joint 68\% and 95\% confidence regions. The red $\times$ at the origin corresponds to zero additional density in both belt intervals, with the densities inside 1.5 au and beyond 3.5 au free to vary. It lies outside the 68\% contour and inside the 95\% contour. The dashed line denotes equal densities in the two intervals.}
\label{fig:radius}
\end{figure}

A shell near the outer edge of the belt occupies a larger volume than an equally thick shell near the inner edge. Does it also have a larger effect on the fitted density? To find out, we divide the region from 1.5 to 3.5 au into eight shells, each 0.25 au wide. For each shell, Fig.~\ref{fig:radius}a compares its share of the volume with the change in the fitted uniform density per unit density added to that shell. The outermost shell contains 21.6\% of the belt volume, yet contributes only 3.86\% of the response to a uniform density. The largest response comes from 2.25--2.50 au.

The reason is particularly simple for an asteroid that always stays inside the inner radius of a shell. Increasing the mass in that shell has no effect on the asteroid. Matter closer to the Sun, however, can continue to accelerate the asteroid long after it has crossed the shell. The dates of the observations and the changes in the fitted orbit further affect the sensitivity. We find that the region from 1.5 to 3.5 au contributes 97.3\% of the response of the uniform fit.

To study the two halves of the belt separately, we divide the region around the Sun into four zones, with boundaries at 1.5, 2.5 and 3.5 au, and fit their densities simultaneously. Figure~\ref{fig:radius}b shows the two densities within the belt. An increase in one can be partly compensated by a decrease in the other. The correlation coefficient is $-0.475$. The hypothesis of vanishing additional density in both belt intervals is consistent with the observations ($p=0.247$). In this test the two densities outside the belt remain free. The red cross thus tests a different hypothesis from that of zero uniform density in Sec.~\ref{sec:uniform}.

The mass between two radii is proportional to the \emph{volume-weighted} mean density between them. The weights in Fig.~\ref{fig:radius}a differ appreciably from the volume fractions. Consequently, applying Eq.~\eqref{main:limit} to a nonuniform distribution can give an incorrect bound on the mass in the belt. We quantify this effect below.

\section{Density limits across the asteroid belt}

For Bennu and Apophis, each bound was associated with the region sampled by one asteroid~\cite{tsairho,tsaitalk}. With Gaia, individual orbits cross several radial intervals. We use these crossings to fit the densities in eight shells of width 0.25 au within the belt, together with the densities in the two exterior regions. We then ask how well we can determine the density averaged over a given range of radii.

\begin{figure}[tbp]
\centering\includegraphics[width=\linewidth]{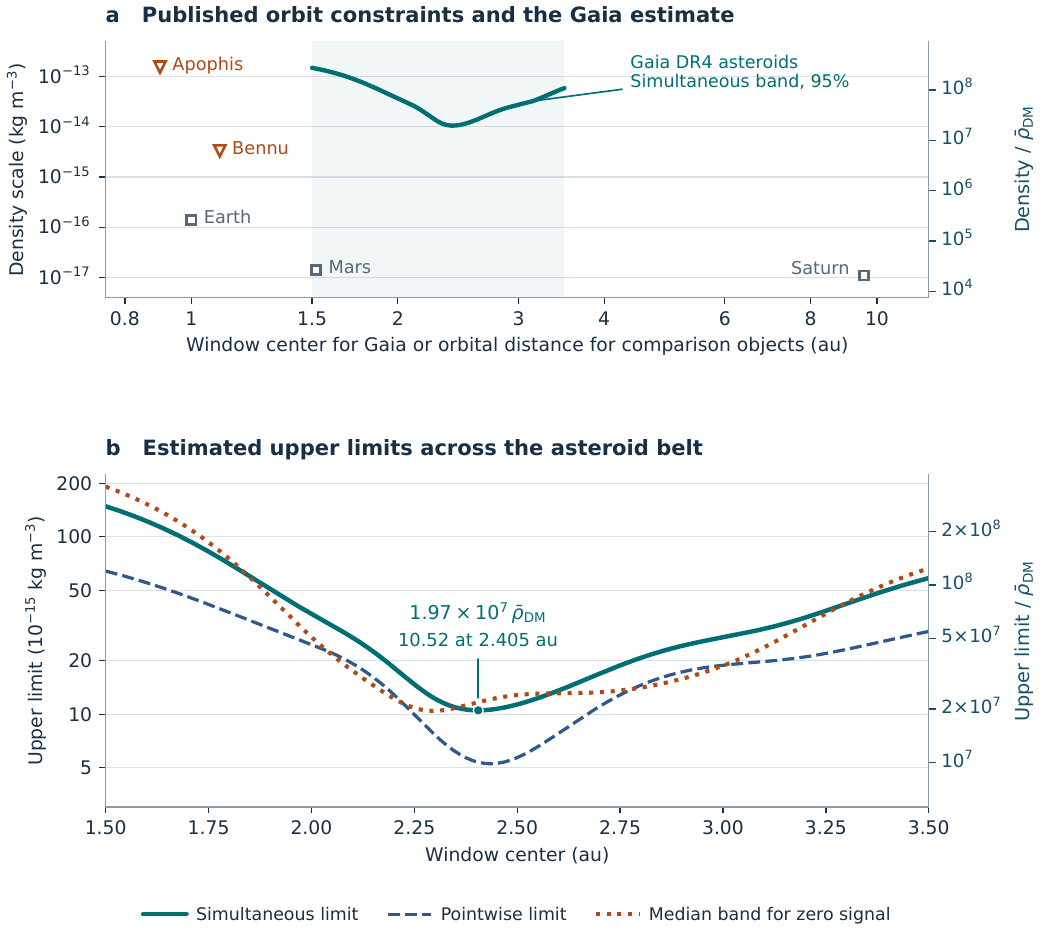}
\caption{Upper limits on the DM density averaged over a Gaussian window of standard deviation 0.25 au, weighted by volume. In both panels the right axis gives the density in units of the standard direct detection value for the solar neighborhood, $\rhoGal=\rhoGalSI$.
\textbf{a}, The solid curve gives the simultaneous 95\% upper limit over all window centers in the shaded region, accounting for the three window widths (0.125, 0.25 and 0.50 au). The triangles show the limits from Apophis and Bennu~\cite{tsairho} and the squares the density scales inferred from planetary perihelia~\cite{pitjev}, each at its characteristic orbital distance. The probes sample different volumes and use different uncertainty estimates.
\textbf{b}, The dot marks the minimum of the same solid curve, $\radialRatio\,\rhoGal$ near 2.41 au. The dashed curve applies to a single center and width chosen in advance. The dotted curve gives the median simultaneous limit at each center for zero additional density and the fitted noise scale.}
\label{fig:curve}
\end{figure}

Let $\hat{\boldsymbol\rho}$ denote the eight fitted belt densities and $C_\rho$ their covariance after allowing both exterior densities to vary. We consider a Gaussian window of standard deviation $s$ centered at $R$. The fraction of the weight in a shell extending from $a_j$ to $b_j$ is
\begin{equation}
 w_j(R;s)=\frac{\displaystyle\int_{a_j}^{b_j}r^2
 \exp[-(r-R)^2/(2s^2)]\,{\rm d}r}
 {\displaystyle\int_{1.5\,\au}^{3.5\,\au}r^2
 \exp[-(r-R)^2/(2s^2)]\,{\rm d}r}.
 \label{eq:weights}
\end{equation}
The factor $r^2$ comes from the volume element. At the belt boundaries we truncate the window and normalize it over the part inside the belt. The horizontal coordinate in Fig.~\ref{fig:curve} is the window center. Near either edge the mean radius sampled by the window lies closer to the middle of the belt.

For the weight vector $w$ the fitted average, its standard error and its upper limit are
\begin{equation}
 \hat m_R=w^\mathsf{T}\hat{\boldsymbol\rho},\qquad
 e_R=\sqrt{w^\mathsf{T} C_\rho w},\qquad
 U_k(R;s)=\max\{0,\hat m_R+k e_R\}.
 \label{eq:scan}
\end{equation}
A transfer of mass between neighboring shells can leave a trajectory nearly unchanged. The average over these shells can then be much better determined than the density of either shell alone. The off-diagonal terms of $C_\rho$ account for this correlation.

The factor $k$ specifies how many standard errors we add to the fitted average. For a radius and width specified in advance, we use the one-sided 95\% Student quantile. If we wish to quote the strongest limit after inspecting the entire curve, we must account for the choice of radius. We also account for the three widths considered, $s=0.125$, 0.25 and 0.50 au. Section~\ref{sec:band} describes how we use the correlations between overlapping windows to obtain a simultaneous band~\cite{sunloader,davies}.

For $s=0.25$ au we find $k=2.93809$. The simultaneous 95\% upper limit reaches its minimum near $R=2.41$ au,
\begin{equation}
 \min_R U_k(R;0.25\,\au)=10.52\times10^{-15}\,\kgm=\radialRatio\,\rhoGal .
 \label{eq:lowest}
\end{equation}
The bound applies to the average over neighboring shells. A component much narrower than the window could have a higher peak density. The minimum can shift as the measured positions fluctuate. Its location gives no evidence for a preferred radius of a DM distribution. Equations~\eqref{main:limit} and~\eqref{eq:lowest} follow from the same astrometry, so treating them as independent measurements would count the Gaia observations twice.

\FloatBarrier
\section{How radial structure changes coverage}\label{sec:cover}

\begin{figure}[tbp]
\centering\includegraphics[width=\linewidth]{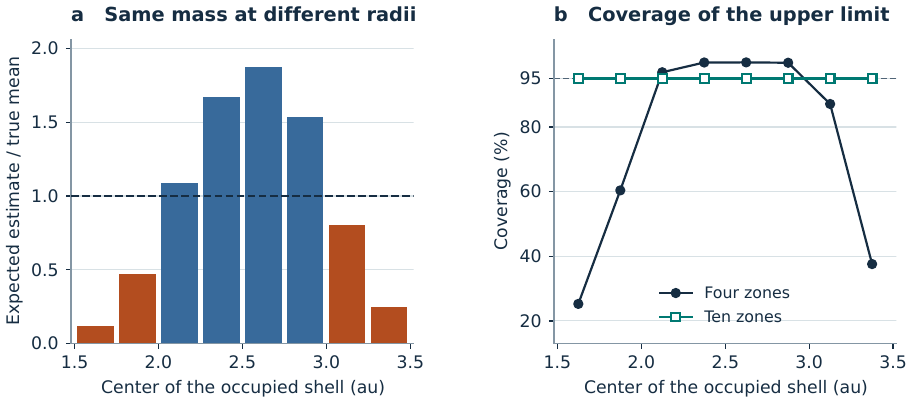}
\caption{Effect of redistributing a fixed mass of $4.43\times10^{21}$ kg within the asteroid belt.
\textbf{a}, Each bar corresponds to placing all the mass in one 0.25-au shell. We divide the expected belt mean from the four-zone fit by the true mean of $8\times10^{-15}\,\kgm$. The dashed line denotes exact recovery on average. Orange bars indicate an underestimate and blue bars an overestimate. The ratio ranges from 0.116 to 1.876.
\textbf{b}, Fraction of $2^{20}$ simulated experiments per shell in which the upper limit includes the true mean. The four-zone fit (circles) allows two densities within the belt. The ten-zone fit (squares) allows eight. We refit the noise scale in every realization and keep the observing geometry fixed. The dashed line denotes 95\% coverage. Lines connecting the symbols guide the eye.}
\label{fig:coverage}
\end{figure}

Suppose we keep the total mass fixed and move it from one part of the belt to another. Would we recover the same mass in an orbit fit? For this test we choose a belt mean of $8\times10^{-15}\,\kgm=1.50\times10^7\,\rhoGal$. Multiplying this density by the volume between 1.5 and 3.5 au gives the trial mass of $4.43\times10^{21}$ kg used in Fig.~\ref{fig:coverage}. We chose it to be close to the sensitivity of the fit.

In each experiment we place all the mass in one of the eight shells. We then fit the four-zone model of Sec.~\ref{sec:where}, which permits only two independent densities within the belt. Figure~\ref{fig:coverage}a shows the expected fitted mean divided by the true mean. On average the fit recovers only about 12\% of the mass when it lies between 1.50 and 1.75 au. Moving the same mass to 2.50--2.75 au gives an estimate almost twice the true mass.

We define the coverage as the fraction of repeated experiments in which the upper limit includes the input mean. As shown in Fig.~\ref{fig:coverage}b, the nominal 95\% upper limit from the four-zone fit covers the true mean only about 25\% of the time for the innermost shell. The effect depends on the assumed mass. As the mass decreases, the bias becomes less important compared with the measurement uncertainty.

Why is it so difficult to recognize the missing mass from the residuals? For the innermost shell, the bias increases the expected sum of squared residuals in noise units by only 2.60. With $\nu=143{,}654$ degrees of freedom, the standard deviation of this sum due to noise alone is $\sqrt{2\nu}$, or 536 (Sec.~\ref{sec:radial}). The fit can therefore reproduce the positions accurately while missing most of the mass.

Allowing all eight belt densities to vary restores the nominal coverage for the profiles in this experiment. The standard error on the belt mean increases by a factor of 2.52. For the Gaia observations the resulting one-sided 95\% upper limit on the total additional mass between 1.5 and 3.5 au is $6.76\times10^{21}$ kg.

We now return to the trial mass of $4.43\times10^{21}$ kg and place it entirely between 1.500 and 1.625 au, in the inner half of the first shell. We integrate the orbits for this narrower distribution but still fit eight belt densities and two exterior densities. For an input mean of $8\times10^{-15}\,\kgm$, we recover $4.59\times10^{-15}\,\kgm$ on average. The nominal 95\% upper limit on the belt mean covers the true value in only 88.5\% of repeated experiments. This result concerns the total mass in the belt. We discuss the coverage of the radial curve separately in Sec.~\ref{sec:band}.

\FloatBarrier
\section{The least detectable distribution of a fixed mass}\label{sec:weak}

In Fig.~\ref{fig:coverage}, the four-zone fit misses most of the mass when we place it near 1.5 au. Is this also where we should put the mass to produce the smallest change in the observed orbits? The two questions have different answers.

Let $f_j$ be the fraction of the mass in shell $j$, with $f_j\geq 0$ and $\sum_j f_j=1$. We first take the additional density outside the belt to be zero. For each choice of the $f_j$ we calculate the angular displacements, weight them by their uncertainties and allow the orbital and other nuisance parameters to vary. We call the length of the remaining displacement vector the signal norm. We compare it with the signal due to the same mass distributed uniformly in the belt.

\begin{figure}[tbp]
\centering\includegraphics[width=\linewidth]{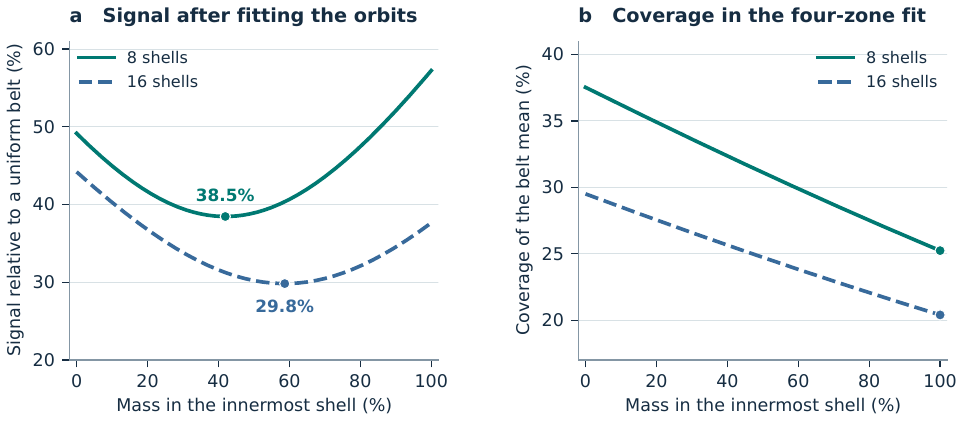}
\caption{Redistributing a fixed mass between the two edges of the asteroid belt.
\textbf{a}, We put the fraction indicated on the horizontal axis in the innermost shell and the rest in the outermost shell. The solid and dashed curves correspond to shell widths of 0.25 and 0.125 au, respectively. We divide the signal after fitting the orbits by that for the same mass distributed uniformly from 1.5 to 3.5 au. The additional density vanishes elsewhere. The dots give the minima even when we allow the mass to occupy \emph{all} the shells.
\textbf{b}, Coverage of the upper limit on the belt mean for the same profiles and the mass in Fig.~\ref{fig:coverage}. Here the fit allows two densities in the belt and two outside it, irrespective of the width of the injected shells. The dots indicate the lowest coverage along each curve.}
\label{fig:edges}
\end{figure}

For eight shells we obtain the smallest signal by placing 41.9\% of the mass between 1.50 and 1.75 au and the remaining 58.1\% between 3.25 and 3.50 au. The signal is only 38.5\% of that for a uniform belt. Dividing each shell in half moves the minimum to 58.7\% in the innermost shell and 41.3\% in the outermost shell, and reduces the relative signal to 29.8\% (Fig.~\ref{fig:edges}a). In contrast, the coverage in Fig.~\ref{fig:edges}b is lowest when we put \emph{all} the mass in the innermost shell. A small displacement can be difficult to detect even if the fit recovers the correct mass on average. Conversely, the fit can assign too little mass to a larger displacement if it assumes the wrong radial distribution.

There is a simple reason why both edges enter the solution. Many asteroids stay inside the outer shell and feel little or no attraction from it. An asteroid outside the inner shell feels its attraction as if the mass were at the Sun. Once we refit the orbits, the two shells affect largely different sets of measurements. In the eight-shell fit the two patterns of displacement are nearly perpendicular. The cosine of the angle between the uncertainty-weighted vectors is $+0.065$, close to zero. The small signal in Fig.~\ref{fig:edges}a arises because each edge is poorly probed, even though the two forces do not cancel.

The minimum also depends on how narrowly we allow the mass to be concentrated. If we require the density nowhere in the belt to exceed twice its mean, the minimum signal for 16 shells rises to 54.2\% of the uniform value. Moving the boundaries of the belt moves the mass in the minimizing distribution with them (Sec.~\ref{sec:boundary}). The observations give no indication that matter actually accumulates at either boundary.

The least detectable profile also gives us a way to bound the total mass without knowing how it is divided among the shells. As in the radial analysis, we now fit the two exterior densities and determine the minimum again. We use the component of the measured displacement along this new direction. For a given mass, the expected component is smallest for the minimizing profile. For 16 shells of width 0.125 au, with a nonnegative constant density in each, we obtain the nominal one-sided 95\% limit
\begin{equation}
 M_{\rm DM}(1.5\text{--}3.5\,\au)<9.24\times10^{21}\,\mathrm{kg}.
 \label{eq:masslimit}
\end{equation}
Among one-sided linear tests with a fixed false alarm probability, this choice maximizes the detection probability for the least favorable profile (Sec.~\ref{sec:maximin}). For the particular positions measured by Gaia, another test could give a smaller upper limit. The mass limits here and in Sec.~\ref{sec:cover} use the same observations and different assumptions about radial structure. Neither applies to an arbitrarily thin shell.

\section{Interpreting the limits}

How much DM would the belt contain at the mean density of the solar neighborhood? The spherical region between 1.5 and 3.5 au has volume $V=5.54\times10^{35}\,\mathrm{m}^3$. At the reference density it would contain only $\rhoGal V=2.96\times10^{14}$ kg of DM. The mass limits in Secs.~\ref{sec:cover} and~\ref{sec:weak} correspond to mean densities of $2.28\times10^7\,\rhoGal$ and $3.12\times10^7\,\rhoGal$, respectively. These averages give equal weight to equal volumes throughout the belt. The limit in Fig.~\ref{fig:curve} instead emphasizes a range of radii around each window center.

Ordinary matter can mimic a DM signal. The asteroid belt has a measured mass of $2.39\times10^{21}$ kg~\cite{belt,jplconstants}, concentrated near the ecliptic. A spherical distribution produces a radial force in every orbital plane. Orbits of different inclinations help separate the two contributions, although uncertainties in asteroid masses and unresolved material remain important.

Neglecting the shift of the center of light gives a large negative fitted density and an artificially stringent limit. Even with this correction, asteroid (8544) has an unusually large absolute score (Sec.~\ref{sec:scores}). Two transits less than two hours apart account for a third of its signed score, yet the discrepancy persists when we omit both. An independent sample spanning similar brightnesses, phase angles and scan directions would help calibrate the uncertainties.

Future observations could revisit the same asteroids years later, at orbital phases poorly sampled by Gaia. We can predict when the trajectories with and without DM will differ most after refitting each orbit. Radar ranging would also measure the displacement along the line of sight (Sec.~\ref{sec:radar}).

\section{Methods}

\subsection{Astrometry}
Within each transit we average the measurement times, right ascensions, declinations and geocentric positions of Gaia. We account for the wrap in right ascension at $360^\circ$ before averaging. We compare the observed and predicted directions in the tangent plane using the covariance
\begin{equation}
 C_i=\overline S_i+\frac{\overline R_i}{n_i}+(0.5\,\mathrm{mas})^2 I_2
 \label{eq:noise}
\end{equation}
for transit $i$. We average the systematic and random covariance matrices, $\overline S_i$ and $\overline R_i$, over the $n_i$ accepted detector positions (Sec.~\ref{sec:sample}). Only the random contribution decreases as $1/n_i$. The identity matrix $I_2$ gives both coordinates the same extra variance. Gaia models errors that depend on brightness and scan direction~\cite{astroerror}, and earlier work addresses shifts of the center of light~\cite{fuentes}. Neither calibrates our additional 0.5 mas uncertainty.

\subsection{Orbit determination}
We integrate each test asteroid in the Solar System barycentric frame with DOP853, an eighth-order Runge--Kutta method~\cite{hairer}. We take the positions of the Sun and planetary systems through Pluto from DE440s, treating the Earth and Moon separately~\cite{park}. CODES supplies the positions of 300 perturbing asteroids~\cite{codes}. We omit self-attraction and include the solar Schwarzschild acceleration, light travel time and solar light deflection.

We first fit each initial position and velocity iteratively. In the joint fit we vary them again along with two amplitudes per asteroid. Thermal recoil gives a transverse acceleration proportional to $r^{-2}$. The center of light shifts sunward by an angle proportional to $\sin\alpha/\Delta$, where $\alpha$ is the Sun--asteroid--Gaia angle and $\Delta$ the distance from Gaia to the asteroid.

We vary $GM_\odot$, the initial position and velocity of the Earth--Moon barycenter, the orientation and spin of the reference frame, the masses of Ceres, Pallas and Vesta, the solar quadrupole and the mass of a ring representing unresolved belt material. We place the ring in the ecliptic at 2.8 au and smooth its gravitational field over 0.35 au to keep the force finite at the ring. In addition to these 18 shared parameters, we fit three rotations in each of 279 observing weeks, removing three overall rotations already included in the frame orientation.

\subsection{Extracting the density}
We express the fitted density as $\rho=b\rho_\star$, where $\rho_\star=\rhou=1.87\times10^6\,\rhoGal$. Let $e$ be the observed minus calculated positions at zero DM density and $g$ the predicted displacement per unit $b$. We weight both by $W$, with $W^\mathsf{T}W=C^{-1}$ and $C$ the block diagonal matrix of the transit covariances $C_i$. The orthogonal projector $P$ removes displacements reproduced by varying the other parameters~\cite{fwl}. With $y=PWe$ and $d=PWg$, the fitted coefficient and its squared standard error are
\begin{equation}
 \hat b=\frac{d^\mathsf{T}y}{d^\mathsf{T}d},\qquad
 s_b^2=\frac{\|y-d\hat b\|^2}{\nu\,d^\mathsf{T}d}.
 \label{eq:proj}
\end{equation}
Each transit supplies two coordinates. After fitting the other parameters (Sec.~\ref{sec:weights}) and one density, $\nu=2(79{,}363)-15{,}068-1=143{,}657$ degrees of freedom remain. For independent Gaussian errors of common unknown variance in the weighted coordinates, the limit is $\rho_\star\max\{0,\hat b+t_{0.95,\nu}s_b\}$, where $t_{0.95,\nu}$ is the 95th percentile of Student's distribution. Section~\ref{sec:tests} considers correlated errors. We use NumPy, SciPy, pandas and Matplotlib~\cite{numpy,scipy,pandas,matplotlib}.

\FloatBarrier
\section{Data availability}
The Gaia astrometry is available from the \href{https://gea.esac.esa.int/archive/}{ESA Gaia Archive}~\cite{dr4,ssosource}. The Jet Propulsion Laboratory provides the ephemerides and radar observations~\cite{park,codes,radar}. The processed data and analysis code supporting this study are available from the corresponding author upon reasonable request. We will make the data and code publicly available in a research repository upon journal publication.

\section{Acknowledgements}
Y.-D.~T. thanks Mariela Galaviz for carefully reviewing the draft and providing critical comments, leading to significant improvements to the paper. In particular, she identified the large normalized scores of individual asteroids, investigated the least detectable mass distributions and derived the connection to a maximin test and a conditional mass bound. She also suggested studying how correlations among the measurements affect this test. Y.-D.~T. acknowledges support from the Royal Society through a Dorothy Hodgkin Fellowship and thanks the University of Manchester and the University of Sheffield for start-up support.

This work uses data from the European Space Agency mission \href{https://www.cosmos.esa.int/gaia}{Gaia}, processed by the \href{https://www.cosmos.esa.int/web/gaia/dpac/consortium}{Gaia Data Processing and Analysis Consortium} (DPAC).
We acknowledge the Jet Propulsion Laboratory, the Navigation and Ancillary Information Facility and the International Earth Rotation and Reference Systems Service for supporting data.

\begin{samepage}
\section{Use of artificial intelligence}\label{sec:ai}
We used OpenAI ChatGPT and Codex to assist with the analysis, numerical tests, code development, and manuscript polishing. Anthropic Claude was used to check the numerical results and equations.
The organic intelligence of the author is responsible for this work.
\end{samepage}

\clearpage
\setcounter{secnumdepth}{3}
\fancyhead[L]{\small\itshape\color{muted}Supplementary Information}
\setstretch{1.015}
\setcounter{section}{0}\setcounter{table}{0}\setcounter{figure}{0}\setcounter{equation}{0}
\renewcommand{\thesection}{S\arabic{section}}
\renewcommand{\thetable}{S\arabic{table}}
\renewcommand{\thefigure}{S\arabic{figure}}
\renewcommand{\theequation}{S\arabic{equation}}
\renewcommand{\theHtable}{S.\arabic{table}}\renewcommand{\theHfigure}{S.\arabic{figure}}
\renewcommand{\theHequation}{S.\arabic{equation}}\renewcommand{\theHsection}{S.\arabic{section}}

\begin{center}
{\Large\bfseries Supplementary Information\par}\vspace{6pt}
{\large Constraints on the Radial Distribution of Dark Matter\\from Gaia DR4 Asteroid Orbits\par}
\vspace{5pt}
Yu-Dai Tsai
\end{center}

\noindent
A change in the mass distribution around the Sun affects the motion of both the asteroid and the observer. We first describe how we select the observations and calculate the change in the apparent direction of the asteroid. We then explain how a good fit to the observed positions can underestimate the enclosed mass. Finally, we examine the transits of individual asteroids, the radial resolution of the measurement and the distribution of a given mass that would be most difficult to detect.

\section{Which observations enter the fit?}\label{sec:sample}

We identify each asteroid in Gaia DR4 by its number and object type, since an asteroid and a satellite can share a number~\cite{ssosource,dr4}. We queried 2,192 numbers in fourteen groups of 80 consecutive numbers and six additional intervals. We reconstructed these last six intervals from the target identities and observation counts. This exploratory selection may favor some types of orbit over others.

Gaia assesses each detector measurement and the transit as a whole~\cite{dr4}. We require a transit with at least one good position and use only the individual positions that Gaia rates as good. Gaia can still reject a position when fitting the orbit~\cite{archive}. We therefore average only positions explicitly accepted in that fit. A rejected measurement does not disqualify the other positions in the same transit.

Of the 2,176 sources returned by the archive, 2,050 had accepted positions and a catalog orbit. Requiring at least 15 accepted transits spanning at least 900 days left 1,777 asteroids. We use the catalog orbit to start the fit without imposing a prior from its covariance.

We construct the random and systematic covariance matrices in Eq.~\eqref{eq:noise} from the reported angular uncertainties and correlations. The right ascension uncertainty already includes the cosine of the declination~\cite{dr4}.

In the first ten groups alone, more than 19,000 transits also appear in the earlier Gaia Focused Product Release~\cite{fpr,fprflag}. We use only DR4 to avoid counting these observations twice.

To test how the rejection of individual positions affects the density estimate, we restored the 1,061 published positions rejected by the Gaia orbit fit for these same asteroids. We then recomputed the transit averages and refitted the orbits. A few objects had a large influence on the least-squares estimate. Five asteroids accounted for approximately half of the weighted sum of squared residuals in the individual orbit fits. Giving large residuals less weight with the Huber loss~\cite{huber} brought the estimate back to within one standard error of the result for the accepted observations. We cannot recover transits removed before publication~\cite{gaiaangles} or infer which measurements Gaia would have accepted in the presence of an additional force.

\section{From a force to an angular displacement}\label{sec:angles}

Consider a shell of constant density $\rho_j$ between $a_j$ and $b_j$. By the shell theorem, its contribution to the heliocentric acceleration is
\begin{equation}
 \delta\mathbf a_j=-\frac{4\pi G\rho_j}{3}
 \frac{\min(r,b_j)^3-\min(r,a_j)^3}{r^3}\,\mathbf r .
 \label{eq:force}
\end{equation}
This expression vanishes inside the cavity. Outside the shell it gives the inverse-square force of its total mass. We take the inner region down to the Sun and extend the outer region beyond the largest distance reached by any of the trajectories. If all the densities are equal to $\rho$, the contributions from each shared shell boundary cancel in the sum. The remaining numerator is $r^3$, giving the uniform-density acceleration in Eq.~\eqref{eq:uniformforce}.

Gaia reports observation times in barycentric coordinate time. We convert them to the barycentric dynamical time used by the ephemeris, following the International Astronomical Union definition~\cite{iautdb}. We rescale distances and time intervals by the same factor, so velocities are unchanged. We add the state of the Sun to each heliocentric initial state. We rotate the CODES positions to the equatorial axes specified by the kernel and add the DE440s position of the Sun. We take the gravitational parameters from DE440~\cite{gmde440,de440header}. The CODES trajectories were calculated with an earlier planetary ephemeris, DE405~\cite{codes}. We use them without recomputing the trajectories of the perturbing asteroids for DE440s. This is an approximation.

For the nominal position of Gaia we add its reported geocentric position to the position of the Earth. To calculate the response of Gaia to the additional density, we integrate the change in the orbit of the Earth--Moon barycenter under Eq.~\eqref{eq:force} and the linearized solar tide. We hold Gaia's displacement from that barycenter fixed. The force from a change in any of the three fitted asteroid masses acts only on the target in this approximation. A joint determination of the planetary ephemeris and the asteroid orbits would allow a more general response.

Let $\mathbf x(t_{\rm e})$ be the position of the asteroid at emission and $\mathbf o(t)$ that of Gaia at reception. Before correcting for light deflection, their separation $D$ and the unit vector $\mathbf p$ towards the asteroid satisfy
\begin{equation}
 D\mathbf p=\mathbf x(t_{\rm e})-\mathbf o(t),\qquad t_{\rm e}=t-D/c .
\end{equation}
A displacement along the line of sight changes the time at which the light left the asteroid. To see how this affects its apparent direction, let $\delta\mathbf d$ be the change in the separation vector at fixed emission and reception times. Differentiating the two equations gives
\begin{equation}
 \delta t_{\rm e}=-\frac{\mathbf p^\mathsf{T}\delta\mathbf d}
 {c+\mathbf p^\mathsf{T}\dot{\mathbf x}},\qquad
 \delta\mathbf p=\frac{I-\mathbf p\mathbf p^\mathsf{T}}{D}
 \big(\delta\mathbf d+\dot{\mathbf x}\,\delta t_{\rm e}\big).
 \label{eq:light}
\end{equation}
Here $\dot{\mathbf x}$ is evaluated at emission. The matrix $I-\mathbf p\mathbf p^\mathsf{T}$ removes the component along the line of sight. That component still affects the apparent position through the change in emission time. We include solar light deflection for a source at finite distance in the nominal direction~\cite{klioner}. In computing the first variations we keep the Newtonian tidal terms and Eq.~\eqref{eq:light}, neglecting derivatives of the Schwarzschild acceleration and light deflection.

\section{Radial weights in the uniform-density fit}\label{sec:weights}

Let $X_j$ be the weighted angular response to a density $\rho_\star$ in region $j$ after the projection in Eq.~\eqref{eq:proj}. The ten columns of $X$ correspond to the eight belt shells and the two regions outside the belt. We label the belt shells $j=1,\ldots,8$ in order of increasing radius and use the remaining two indices for the exterior regions. We denote the true densities in units of $\rho_\star$ by $\theta_j$. Since the uniform response is $d=\sum_j X_j$, the expectation of the fitted coefficient is
\begin{equation}
 {\rm E}[\hat b]=\sum_j h_j\theta_j,\qquad
 h_j=\frac{d^\mathsf{T}X_j}{d^\mathsf{T}d}.
 \label{eq:response}
\end{equation}
The weights $h_j$ sum to unity. A shell has a large weight when its effect on the observed positions resembles that of a uniform density after we refit the orbits. The weights can in principle be negative.

For comparison, the contribution of the same shell to the belt mean is $v_j\theta_j$, with $v_j$ proportional to $b_j^3-a_j^3$ inside the belt and zero outside. We normalize $\sum_j v_j=1$. As Fig.~\ref{fig:radius}a shows, the fit weights some shells more heavily than their volumes would suggest. Multiplying the fitted uniform density by the belt volume can therefore overestimate or underestimate the true mass.

We first fit eight parameters per asteroid, then 18 shared parameters and finally three rotations per week. Three rotations already enter the reference frame, so the fit removes $8(1{,}777)+18+3(279)-3=15{,}068$ independent directions. This leaves 143,658 degrees of freedom before fitting any densities. We checked the calculation using both singular value decomposition and QR factorization.

Fitting four densities leaves $143{,}658-4=143{,}654$ degrees of freedom. We test whether the two belt coefficients vanish by minimizing over the two exterior coefficients at each point in Fig.~\ref{fig:radius}b. The increase in the residual sum of squares at the origin, divided by two and by the residual mean square of the unrestricted fit, gives $F_{2,143654}=1.40$, or $p=0.247$. The two restrictions set both belt densities to zero. A test of equality along the dashed line would impose only one.

\section{How can a good orbit fit underestimate the mass?}\label{sec:radial}

There are two ways in which the four-zone fit can respond to matter concentrated in a narrow shell. It can change the fitted densities, and it can leave part of the displacement in the residuals. Only the second effect is apparent from the goodness of fit. We calculate both effects for the experiment in Fig.~\ref{fig:coverage}.

Let $B$ assign each of the ten regions to one of the four zones. A vector of four densities $\beta$ then gives the profile $B\beta$ and the predicted angular displacements $Z\beta$, where $Z=XB$. The true profile $\theta$ can vary within a zone. Writing $v$ for the volume fractions of Sec.~\ref{sec:weights} and $c=B^\mathsf{T}v$, we find
\begin{equation}
 m=v^\mathsf{T}\theta,\qquad
 \mu\equiv {\rm E}[c^\mathsf{T}\hat\beta]
 =c^\mathsf{T}(Z^\mathsf{T}Z)^{-1}Z^\mathsf{T}X\theta .
\end{equation}
Here $m$ is the true mean density in units of $\rho_\star$ and $\mu$ is the mean that we would infer on average. Their ratio $\mu/m$ gives the height of each bar in Fig.~\ref{fig:coverage}a.

Let $\sigma$ be the true noise amplitude in the weighted coordinates. The standard deviation of the fitted mean is $s_0=\sigma\sqrt{c^\mathsf{T}(Z^\mathsf{T}Z)^{-1}c}$. With $\Pi_Z$ the orthogonal projector onto the columns of $Z$, the part of the signal left in the residuals, in units of $\sigma$, is
\begin{equation}
 \delta=(I-\Pi_Z)X\theta/\sigma .
\end{equation}
In an orthonormal basis for the residual space the noise is a standard Gaussian vector $\xi$ with $\nu=143{,}654$ components. Thus the residual sum of squares in noise units is $Q=\|\xi+\delta\|^2$. It follows a noncentral chi-square distribution with noncentrality $\|\delta\|^2$. The fitted mean and the residuals are independent because they involve orthogonal components of Gaussian noise. The fit estimates the standard error of the mean as $s_0\sqrt{Q/\nu}$. For $m>0$ the limit covers the true mean when $c^\mathsf{T}\hat\beta+t_{0.95,\nu}s_0\sqrt{Q/\nu}\geq m$. Averaging this probability over the residuals gives
\begin{equation}
 {\cal C}={\rm E}_{\xi}\!\left[
 \Phi\!\left(\frac{\mu-m}{s_0}+t_{0.95,\nu}\frac{\|\xi+\delta\|}{\sqrt{\nu}}\right)\right],
 \label{eq:coverage}
\end{equation}
where $\Phi$ is the standard normal cumulative distribution. A downward bias reduces the first term in the argument. An increase in the residual scatter can partly compensate for this bias by raising the second term.

\subsection{Minimum coverage for a fixed belt mass}

For the example in Fig.~\ref{fig:coverage} we fix $m=8$ and adopt the noise amplitude inferred from the four-zone fit. The mass is $4\pi[(3.5\,\au)^3-(1.5\,\au)^3]m\rho_\star/3$. Here $m=8$ means eight times the fitting unit $\rho_\star$. The injected mean density is therefore $8\rho_\star=1.50\times10^7\,\rhoGal$, close to the sensitivity of the measurement.

The innermost shell gives the lowest bar in Fig.~\ref{fig:coverage}a. Could a mixture of shells have even lower coverage? To answer this question, imagine moving a fraction $f$ of the mass from the innermost shell to any combination of the other seven. Compare the two profiles for the same realization of the measurement errors. Let $r_j$ and $\delta_j$ be the ratio $\mu/m$ and residual signal when belt shell $j$ contains all the mass and the excess density vanishes elsewhere. By linearity, both quantities for a mixture are averages weighted by the mass fractions.

For the asteroids in our sample, $r_1=0.116$, the next smallest ratio is 0.250 and $s_0=3.06$. The increase in the first term in Eq.~\eqref{eq:coverage} is at least $fm(\min_{2\leq j\leq 8} r_j-r_1)/s_0>0.34f$ for $f>0$. How much can the second term decrease? We find $\|\delta_1\|^2=2.60$ and $\max_j\|\delta_j\|^2=17.81$. The triangle inequality gives
\begin{equation}
 \big|\,\|\xi+\delta\|-\|\xi+\delta_1\|\,\big|
 \leq \|\delta-\delta_1\|
 \leq f\big(\|\delta_1\|+\max_j\|\delta_j\|\big)<6f .
\end{equation}
The second term can thus decrease by at most $6f\,t_{0.95,\nu}/\sqrt{\nu}<0.027f$. The argument of $\Phi$ increases for every realization of the residual noise. Hence the innermost shell alone gives the minimum coverage, about 25\%, among all nonnegative mixtures at this mass and resolution.

We check Eq.~\eqref{eq:coverage} with Gaussian simulations. We draw the noise in the ten directions spanned by the shell responses and draw its remaining squared length from a chi-square distribution. We use the same draws for all profiles and estimate the noise scale again for each fit. The ten-zone model can describe every profile in this experiment. In this case $\mu=m$ and $\delta=0$, and the usual Student limit has its nominal coverage.

We can also average Eq.~\eqref{eq:coverage} directly. First draw $J$ from a Poisson distribution of mean $\|\delta\|^2/2$ and then draw $Q$ from a central chi-square distribution with $\nu+2J$ degrees of freedom. This gives the required noncentral distribution of $Q$. We average the resulting noncentral Student probabilities over $J$ and check the result by direct integration over $Q$. For the narrower shells in Sec.~\ref{sec:cover} we use the noise amplitude inferred from the eight-shell fit, with $\nu=143{,}648$. Placing all the mass between 1.500 and 1.625 au gives $\mu=4.59$, $s_0=7.70$ and $\|\delta\|^2=0.393$. With the true mean $m=8$, Eq.~\eqref{eq:coverage} then gives the 88.5\% coverage reported in Sec.~\ref{sec:cover}. The fitted mean is biased low even though the expected increase in the sum of squared residuals is less than one noise unit.

\section{A possible test with radar ranging}\label{sec:radar}

Gaia measures the direction to an asteroid. Radar can also measure its distance along the line of sight through the round-trip light time $\tau$. In the simplest approximation this distance is $c\tau/2$. A precise prediction requires the position of the station at transmission and reception, the position of the asteroid at reflection and the transformation from terrestrial to celestial coordinates~\cite{iers,erfa}.

We searched the radar observations compiled by the Jet Propulsion Laboratory from August 2014 through November 2019 for delays measured at a single transmitting and receiving station and referred to the center of mass~\cite{radar}. Of the 26 asteroids with a suitable delay and sufficient Gaia observations, only (90075) belongs to our sample. It has one such delay. No radar measurement enters our DM limits.

To use the other targets one would first fit their optical positions. For each trial density one should then predict the radar delay \emph{after} readjusting the optical orbit. Otherwise, the change in the predicted range includes displacements that the optical fit can absorb. Several echoes from the same asteroid share an orbital uncertainty, and predictions for different asteroids share uncertainties in the ephemeris and reference frame.

\section{Systematic effects and checks on the orbit model}\label{sec:tests}

\subsection{Motion of the center of light}
For a partially illuminated asteroid the center of light generally lies closer to the Sun on the sky than the center of mass. We calculate the phase angle from the positions of the Sun, asteroid and Gaia. The angle in the DR4 archive is in radians despite its label in degrees~\cite{dr4,gaiaissues}. Over the range of angles sampled by Gaia, the displacement for a diffusely reflecting Lambert sphere~\cite{lambert} is nearly proportional to the sine of the phase angle. Replacing the sine dependence by the Lambert law changes the uniform-density limit by less than 2\%. The two prescriptions agree most closely where the data are most abundant. This comparison gives little information about irregular shapes or changes in the apparent position as the asteroid rotates.

Thermal emission also changes the orbit itself. Omitting the transverse acceleration substantially reduces the formal uncertainty, since a change in orbital phase can then be attributed to fewer parameters. Direct radiation pressure and radial thermal recoil introduce another ambiguity. A radial force proportional to $r^{-2}$ is equivalent to changing the solar mass separately for each asteroid. The acceleration due to radiation pressure depends on the area per unit mass and the solar irradiance~\cite{iaub3}. We fit a single solar mass and do not vary a separate radial acceleration for each object.

\subsection{A tidal field in the orbital plane}
A uniform density produces an acceleration proportional to $-\mathbf r$. The gradient of this acceleration has a nonzero trace, whereas the tidal field of distant matter in a region free of its sources has zero trace. The distinction can disappear in a single plane. To see why, take $S=I-3\mathbf n\mathbf n^\mathsf{T}$, where $I$ is the identity matrix and $\mathbf n$ is a unit vector normal to the orbital plane. Its trace vanishes, yet $S\mathbf r=\mathbf r$ everywhere in that plane. If both the asteroid and the observer stayed in the plane the two accelerations could be identical. The distribution of orbital inclinations breaks this degeneracy. When we allow all five components of a symmetric traceless tidal field to vary, about two thirds of the information on the uniform density remains at fixed noise amplitude.

\subsection{Errors shared by several measurements}
A displacement of the center of light due to an irregular shape can affect many transits of that object. An error in Gaia's orientation can affect many objects at nearly the same time. To allow for both possibilities, we estimate the variance by grouping the contributions to the fit by asteroid and by week. We add these two estimates and subtract the contribution counted twice from observations of the same object in the same week~\cite{cgm}. For the uniform fit this increases the standard error by about 14\%. For the mass limit in Eq.~\eqref{eq:masslimit}, the same procedure gives a standard error smaller by 2.5\% when we keep the direction of the test fixed. The two fits give different weights to the same transits. In particular, a shift common to several transits can add to the signal in one fit and largely cancel in the other.

For each transit we resolve the positional residual along the two principal axes of its uncertainty ellipse and divide each component by its assigned uncertainty. If a common noise scale describes both directions, the mean squares should agree after allowing for the fitted parameters. We find a mean square close to one in the more precise direction and about 1.25 in the other. This difference and the dependence on the uncertainty floor suggest that the common scale is an approximation. A rotation constant within a fitted week is absorbed by the frame fit. A rotation that changes partway through a week can leave a correlated displacement.

\subsection{Contributions of individual asteroids}\label{sec:scores}

An asteroid can have little weight in the determination of the density and still have a large residual in just the direction we expect from DM. To distinguish these two effects, let $r=y-d\hat b$ be the residual in Eq.~\eqref{eq:proj} and $I_d=d^\mathsf{T}d$. Write $d_a$ for the vector equal to $d$ on asteroid $a$ and zero elsewhere. We define its share of the information $p_a$, its contribution $S_a$ to the score in units of $b$, and its normalized score $z_a$ by
\begin{equation}
 p_a=\frac{d_a^\mathsf{T}d_a}{I_d},\qquad
 S_a=\frac{d_a^\mathsf{T}r}{I_d},\qquad
 z_a=\frac{S_a}{s_b\sqrt{p_a}} .
 \label{eq:score}
\end{equation}
The $p_a$ sum to one, whereas the $S_a$ sum to zero by the normal equation for $\hat b$. Thus $z_a$ measures the component of the residual along the predicted displacement for that asteroid, in units of the fitted noise scale.

\begin{figure}[tbp]
\centering\includegraphics[width=\linewidth]{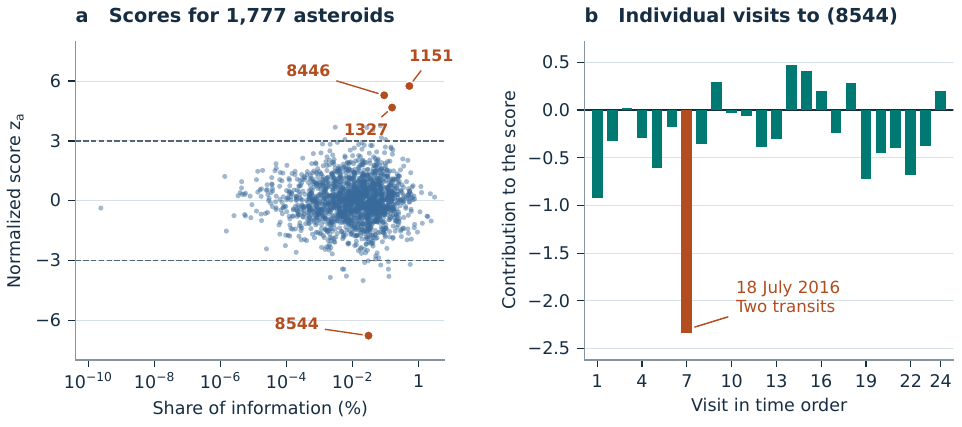}
\caption{Contributions to the uniform-density fit.
\textbf{a}, Normalized score of each asteroid versus its share of the information after fitting the other parameters. The horizontal scale is logarithmic. We label the four largest absolute scores and indicate $z_a=\pm3$ by dashed lines.
\textbf{b}, Contributions to $z_a$ for (8544) in chronological order. We group successive transits into one visit until the gap exceeds one day. Each bar gives the sum from that visit in the full fit. The orange bar contains the two transits on 18 July 2016. The sum of the bars is $-6.775$. Removing a visit and fitting the orbit again also changes the contributions from the remaining visits.}
\label{fig:scores}
\end{figure}

The four most prominent objects in Fig.~\ref{fig:scores}a are (8544), (1151), (8446) and (1327), with scores $-6.775$, $+5.754$, $+5.289$ and $+4.672$, respectively. Asteroid (8544) accounts for only 0.030\% of the information. Removing it raises $\hat b$ by 0.30. Removing (1151) lowers $\hat b$ by 1.07, although its absolute score is smaller.

For (8544) we have 63 transits in 24 visits. Two transits on 18 July 2016, separated by 107 minutes, contribute $-2.33$ to $z_a$ (Fig.~\ref{fig:scores}b). The phase angles were $20.57^\circ$ and $20.59^\circ$ and the scan position angles were both close to $340^\circ$ east of north. Together the two transits account for 34.4\% of the signed score. Omitting any one transit and repeating the linear fit leaves $|z_a|\geq5.58$. Omitting both, integrating the orbit again and repeating the joint fit gives $z_a=-3.41$. Changing the orbit changes the weights of the remaining transits in Eq.~\eqref{eq:score}. This is why the decrease in $|z_a|$ exceeds 2.33. We also omit each of the 24 visits in turn and refit the orbit and the shared parameters. The resulting scores range from $-7.79$ to $-3.41$.

Dividing the observed arc into three equal time intervals gives contributions of $-2.31$, $-3.17$ and $-1.29$. We also find a negative sum in each of the three occupied $5^\circ$ intervals in phase angle and each of the four $45^\circ$ intervals in scan orientation, taken modulo $180^\circ$. These partitions reuse the same observations. They show that the negative contributions extend beyond one visit, but do not identify their origin. By comparison, for (1151) the removal of a single transit can reduce the score to $+1.04$.

\subsection{A check of the error model}\label{sec:tails}

How often would one find such an extreme score among 1,777 asteroids? The same fit determines all the scores and the scale in their denominator. Under the Gaussian model of Eq.~\eqref{eq:proj} with the correct mean and fixed design, the direction $r/\|r\|$ is uniform on the unit sphere in the $\nu$-dimensional residual space. Let
\begin{equation}
 M=P-dd^\mathsf{T}/I_d,\qquad
 q_a=\frac{d_a^\mathsf{T}M d_a}{d_a^\mathsf{T}d_a}\leq 1-p_a .
\end{equation}
The matrix $M$ projects onto this residual space. The fraction $q_a$ of the squared length of $d_a$ that survives the projection is the variance of $z_a$ under the model. Projecting a uniform direction onto a fixed axis gives
\begin{equation}
 \frac{z_a^2}{\nu q_a}\ \sim\
 {\rm Beta}\!\left(\frac12,\frac{\nu-1}{2}\right).
 \label{eq:beta}
\end{equation}
Thus fitting the shared parameters reduces the variance of some scores appreciably below unity. The largest absolute score, $x=6.774657$, comes from asteroid (8544). Summing the tail probabilities at this threshold over all asteroids gives
\begin{equation}
 \Pr\!\left(\max_a |z_a|\geq x\right)
 \leq\sum_a\Pr(|z_a|\geq x)\ \leq\ 1.304\times10^{-8}.
 \label{eq:tail}
\end{equation}
This bound includes the search over asteroids at the adopted floor and requires no independence between scores. It does not include a search over error models. We expect 4.18 asteroids with $|z_a|>3$ and find 23. This discrepancy is a test of the assumed mean and noise together. It neither indicates a DM signal nor tells us how often the density limit would miss the true value.

We can also use the scores to estimate the standard error $s_{\rm ast}$ of $\hat b$ when measurements of the same asteroid may be correlated but different asteroids are independent. For $N=1{,}777$ objects,
\begin{equation}
 \frac{s_{\rm ast}^2}{s_b^2}
 =\frac{N}{N-1}\sum_a p_a z_a^2 .
\end{equation}
The weighted sum is 1.240. Including the factor $N/(N-1)$ gives an 11.4\% increase in the standard error. The 14\% increase in Sec.~\ref{sec:uniform} also allows for errors shared by different asteroids observed in the same week. The small weight of (8544) explains why its large score has only a modest effect on this error.

For uncertainty floors of 0, 0.5, 1 and 2 mas, respectively, we find 42, 23, 8 and 2 asteroids with $|z_a|>3$. A larger floor particularly reduces the weight of the more precisely measured direction. At 2 mas the mean square of the normalized residuals in that direction, corrected for the fitted parameters, is only 0.41, compared with 1.11 in the other direction. Choosing a floor to eliminate large scores would give little assurance that the remaining uncertainties are correct.

\subsection{Refitting the sample after removing ten asteroids}

We rank the objects once by $|z_a|$ at 0.5 mas and remove the first ten, including all their transits. These objects account for 427 transits and 1.02\% of the original information. Yet they contribute 22.4\% of the sum $\sum_a p_a z_a^2$ that determines the variance estimated by grouping the observations by asteroid. Starting from the catalog states, we integrate and refit the 1,767 remaining orbits with all 300 perturbers. We then vary the local parameters, shared parameters and weekly rotations again and estimate the residual scale from the 78,936 retained transits. We find $\hat b=3.47\pm2.48$, giving an upper endpoint of $7.55\rho_\star$. Twelve asteroids still have $|z_a|>3$. The minimum of the simultaneous band for $s=0.25$ au decreases by 7.7\%. We chose the ten objects using the residuals themselves. These changes measure sensitivity to the sample selection and do not justify replacing the limits for the full sample.

\subsection{Recovering a known force}
We integrated each orbit with and without an additional uniform density and added the difference in the predicted directions to the observed positions. We included the change in the position of the observer to first order. We then refitted all the initial positions and velocities without the extra force before performing the joint fit. For an input of $20\rho_\star$ the change in the inferred density agreed with the input to one part in a million. In a separate integration test we halved the step limits for 72 asteroids and found that the largest change in position was less than 5 cm. These tests check the numerical propagation and the recovery of a specified signal in the accepted sample. They leave the selection of the observations unchanged.

\section{A limit valid across the asteroid belt}\label{sec:band}

If we move the center of the averaging window by a small distance, most of the same material remains in the window. The errors in the two inferred densities are therefore correlated. We use these correlations to obtain a band that applies at every radius, including those between the points used to draw Fig.~\ref{fig:curve}.

We estimate the covariance of the ten densities from $\rho_\star^2\hat\sigma^2(X^\mathsf{T}X)^{-1}$, with $\hat\sigma^2$ the residual mean square of this fit. We retain the block $C_\rho$ for the eight belt densities after the inversion, so that uncertainties in both exterior densities propagate into the band. For each fixed width $s$, write $LL^\mathsf{T}=C_\rho$ and define
\begin{equation}
 u(R)=\frac{L^\mathsf{T}w(R;s)}{\|L^\mathsf{T}w(R;s)\|},\qquad
 \mathcal L=\int_{1.5\,\au}^{3.5\,\au}\|u'(R)\|\,{\rm d}R .
\end{equation}
The common scale cancels in $u$. The correlation between the estimates at $R$ and $R'$ is $u(R)^\mathsf{T}u(R')$. Thus $\mathcal L$ measures how much the direction of the normalized weights changes as the window moves across the belt.

In units of the true standard deviation, the difference between the true and fitted mean has the distribution of $Z(R)=u(R)^\mathsf{T}\eta$, where $\eta$ is a single vector of eight independent standard normal variates. The estimated standard deviation differs from the true one by a factor $\sqrt{Q/\nu}$, with $Q$ an independent chi-square variate and $\nu=143{,}648$. A band can miss the true curve if $Z$ starts above $k\sqrt{Q/\nu}$ at the inner edge or crosses this level from below.

Since $u^\mathsf{T}u'=0$, the Gaussian variables $Z$ and $Z'$ are independent at a given radius. The standard deviation of $Z'$ is $\|u'\|$. At fixed $Q$, multiplying the density of $Z$ at the threshold by the mean positive part of $Z'$ and integrating over radius gives the expected number of upward crossings~\cite{sunloader,davies}. Averaging over $Q$ then gives
\begin{equation}
 \Pr\!\left\{\sup_R\frac{Z(R)}{\sqrt{Q/\nu}}>k\right\}
 \leq 1-F_{t_\nu}(k)+\frac{\mathcal L}{2\pi}
 \left(1+\frac{k^2}{\nu}\right)^{-\nu/2},
 \label{eq:crossing}
\end{equation}
where $F_{t_\nu}$ is the Student cumulative distribution. Counting several crossings in the same realization makes this bound conservative. Setting a negative upper endpoint to zero can only increase the coverage.

We divide the allowed 5\% probability of missing any part of the three curves equally among the window widths of 0.125, 0.25 and 0.50 au. For each width we therefore choose $k$ so that the right-hand side of Eq.~\eqref{eq:crossing} equals $0.05/3$. This prescription applies to the specified windows. Allowing arbitrary linear combinations of the densities would require a more general construction~\cite{scheffe}. In $2^{20}$ Gaussian trials the bands before truncation covered all three curves at the 401 sampled radii in 96.34\% of the trials. This numerical check concerns the sampled radii. Equation~\eqref{eq:crossing} also accounts for the intervals between them.

Dividing by $\rhoGal$ for the right axes in Fig.~\ref{fig:curve} leaves $k$ and the coverage unchanged. The dotted curve in Fig.~\ref{fig:curve}b answers a different question. If there were no additional density, what limit would we typically obtain at a particular radius? We take the fitted noise amplitude as the true one and allow its estimate to fluctuate. At each radius we take the median of the resulting upper limits. The radius giving the smallest limit can change from one realization to the next.

\subsection{Sensitivity to structure within a shell}
We repeated the integrations with each belt shell divided in half, keeping the two exterior regions. For a window of standard deviation 0.25 au the minimum of the simultaneous band changed by less than 1\%. This stability alone does not establish that the original model resolves the underlying density. In particular, when we placed the mass of Fig.~\ref{fig:coverage} between 2.250 and 2.375 au and fitted the original shells, the simulated coverage of the joint band on the grid fell to about 93\%.

We also tested whether the densities in the two halves of each shell agree. The nominal probability for the eight restrictions together changes from $p=0.011$ under the common noise model to $p=0.14$ when we allow correlations by asteroid and week. We find no robust evidence for structure on this finer scale. The limits in Fig.~\ref{fig:curve} apply to an average of the shell densities under the stated model. They give no pointwise bound on the peak density of a component much narrower than a shell.

\section{Sensitivity to an unknown mass distribution}\label{sec:boundary}

\subsection{The observed orbits and the fitted parameters}

To see which orbits probe the edges of the belt, let $V$ be its volume and $v_j$ the fraction of $V$ in shell $j$. For a total mass $m\rho_\star V$ and mass fractions $f_j$, the density in that shell is $m\rho_\star f_j/v_j$. Thus a response per unit \emph{mass} involves dividing the response per unit \emph{density} by $v_j$. Let $A_j=X_j/v_j$ for the belt columns of Sec.~\ref{sec:weights}. When the exterior densities are free, we first project their two columns out of the data and the belt columns. Denoting the resulting data by $y_\perp$, we have
\begin{equation}
 {\rm E}[y_\perp]=mAf,\qquad
 \|Af\|^2=f^\mathsf{T}G f,\qquad G_{ij}=A_i^\mathsf{T}A_j .
 \label{eq:gram}
\end{equation}
When the exterior densities are fixed at zero, we set $y_\perp=y$ and omit the exterior projection. In a uniform belt the mass fraction of each shell equals its volume fraction, $f_j=v_j$. The ratio plotted in Fig.~\ref{fig:edges}a is $\|Af\|/\|Av\|$.

We construct the matrix $G$ before fitting any parameters and again after each step in the fit. Its diagonal gives the squared signal from each shell separately. Its off-diagonal elements describe how the responses to two shells add. Before refitting the orbits, with eight shells and zero exterior densities, the weakest signal comes from the outermost shell alone. Only 525 asteroids are observed at least once at $r\geq3.25$ au. After the fit they account for 94.7\% of the squared response to that shell. At the other edge, only 51 asteroids are observed at $r<1.75$ au. Their share of the squared response to the innermost shell increases from 16.6\% to 83.2\% as we fit the other parameters. These counts refer to the observed epochs. The trajectory between observations also contributes to the signal.

To isolate the effect of the fit, we hold the mass fractions fixed at the eight-shell minimum of Fig.~\ref{fig:edges}a throughout this comparison. Fitting the initial coordinates leaves 0.0863\% of the original squared signal. After we also allow for thermal recoil, fitting the center of light removes 88.7\% of what remains. Varying $GM_\odot$ next removes another 0.14\% of the remaining signal. If instead we vary $GM_\odot$ last, it removes 1.57\%. A change in the solar mass can be partly compensated by changes in the individual orbits. The losses assigned to different parameters therefore depend on the order in which we fit them. Fixing $GM_\odot$ alone would recover little of the lost sensitivity.

\subsection{Moving the boundaries of the belt}

\begin{figure}[tbp]
\centering\includegraphics[width=\linewidth]{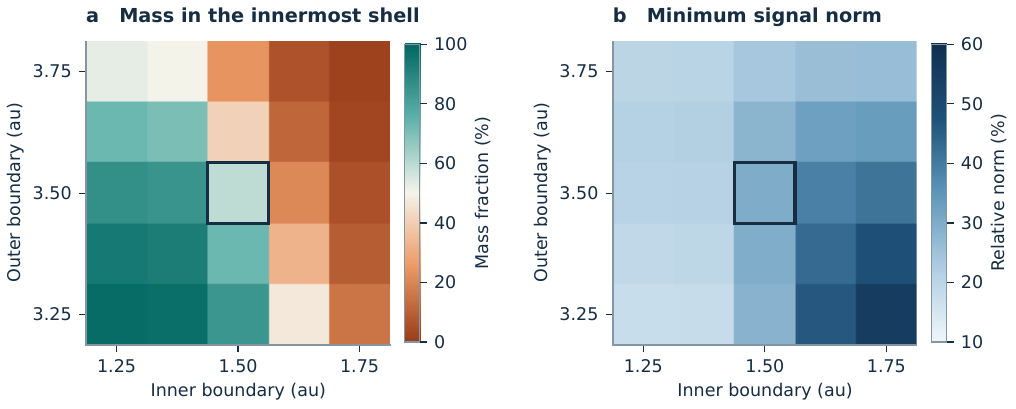}
\caption{Dependence of the least detectable profile on the choice of radial interval. Each square corresponds to a different inner and outer radius. We divide the interval into shells of width 0.125 au, keep the total mass fixed and set the additional density outside the interval to zero. The outlined square marks 1.5--3.5 au.
\textbf{a}, Fraction of the mass in the innermost shell at the minimum. Almost all of the remaining mass is in the outermost shell.
\textbf{b}, Minimum signal as a percentage of that for the same mass distributed uniformly over the indicated interval. The reference signal changes from one square to the next.}
\label{fig:boundary}
\end{figure}

We integrate the response to shells of width 0.125 au from 1.25 to 3.75 au. Adding the columns for adjacent shells allows us to change the two boundaries independently and to adjust the regions exterior to them. For the 25 intervals in Fig.~\ref{fig:boundary}, the two edge shells together contain at least 96.89\% of the mass at the minimum. With both exterior densities free the corresponding fraction is at least 97.64\%. The division between the two edges is much less stable. For example, shifting the entire interval inward by 0.125 au increases the inner fraction in panel a from 58.7\% to 92.4\%. Shifting it outward by 0.125 au reduces this fraction to 11.2\%.

At the original boundaries, allowing both exterior densities to vary and halving the shell width from 0.25 to 0.125 au reduces the squared response to the same mass by 60\% at the inner edge and by 27\% at the outer edge. Only 15 asteroids are observed inside 1.625 au. Asteroid (1139) alone accounts for 43.9\% of the squared response to the first shell in this fit. Removing (1139) and repeating the optimization increases the standard error of the statistic used for Eq.~\eqref{eq:masslimit} by 19\%. Extending the observations of asteroids that cross the inner edge would be particularly useful.

We also repeat the integrations for 32 shells of width 0.0625 au. For zero exterior densities the minimum signal is now 26.9\% of the uniform reference. Restricting the density to at most twice the belt mean gives 54.2\% at both 16 and 32 shells to the precision quoted. The restriction prevents us from putting a finite fraction of the mass in a shell of vanishing thickness. Agreement at these two resolutions does not establish a limit for a continuous distribution.

\subsection{A test for nonnegative shell masses}\label{sec:maximin}

There is a useful relation between the distribution giving the smallest signal and the choice of a statistic to search for it~\cite{goldenshluger}. Let $\mathcal F$ denote the set of allowed mass fractions. We require $f_j\geq 0$ and $\sum_j f_j=1$. The optional density restriction considered above adds $f_j\leq 2v_j$. In either case, any mixture of two allowed profiles is also allowed. Let $f_*$ minimize $\|Af\|$ over the chosen set and define
\begin{equation}
 D=\|Af_*\|,\qquad u=Af_*/D,\qquad D>0 .
\end{equation}
Here $D$ is the smallest signal norm per unit belt mean $m$, and $u$ points along the corresponding pattern of displacements. We measure the component $u^\mathsf{T}y_\perp$ of the data along this pattern.

Transfer a small fraction $\epsilon$ of the mass from $f_*$ to any other allowed profile $f$. The new profile $(1-\epsilon)f_*+\epsilon f$ is allowed. The derivative of its squared signal at $\epsilon=0$ cannot be negative. Hence
\begin{equation}
 u^\mathsf{T}Af\geq D .
 \label{eq:separate}
\end{equation}
For any other unit vector $w$, the smallest response is at most $w^\mathsf{T}Af_*\leq D$. The direction $u$ therefore gives the largest possible minimum response. In Gaussian noise the detection probability at a fixed threshold increases with this response. This is the maximin property for one-sided linear tests with a direction fixed by the design and a common, independently estimated noise scale.

To check the minimum numerically, we calculate $\ell=\min_{f\in\mathcal F}u^\mathsf{T}Af$ for each trial direction. Without a density cap this is the smallest $u^\mathsf{T}A_j$. With a cap we fill shells in increasing order of $u^\mathsf{T}A_j$ up to their allowed masses. The true minimum lies between $\ell$ and the trial norm. They agree to better than one part in $10^8$. At all four uncertainty floors the eight-shell minimum with zero exterior densities uses only the two edge shells.

\subsection{An upper limit for a specified radial resolution}

We now fit both exterior densities and impose no density cap. We estimate $S$ from the residuals of the fit allowing either sign for each density. Since $u$ lies in the column space of $A$, the component $u^\mathsf{T}y_\perp$ is independent of $S$ in the Gaussian model and has mean at least $m\ell$. The one-sided 95\% upper limit on the belt mean in units of $\rho_\star$ is
\begin{equation}
 m_{95}=\max\left\{0,\frac{u^\mathsf{T}y_\perp+t_{0.95,\nu}S}{\ell}\right\}.
 \label{eq:maximin}
\end{equation}
To see this, write $\mu_u=m u^\mathsf{T}Af$. For $m>0$ the upper limit can fall below $m$ only if
\begin{equation}
 \frac{\mu_u-u^\mathsf{T}y_\perp}{S}
 \geq \frac{m\ell-u^\mathsf{T}y_\perp}{S}>t_{0.95,\nu}.
\end{equation}
The leftmost quantity follows Student's distribution. The probability of missing the true mass is therefore at most 5\%. This statement holds separately for each fixed model. Selecting a grid or test by its observed upper limit would require an additional statistical correction.

Fitting 16 belt densities and two exterior densities leaves $\nu=143{,}658-18=143{,}640$ degrees of freedom. We find $u^\mathsf{T}y_\perp=0.0643$, $\ell=0.1091$ and $S=1.068$. The minimizing profile puts 51.67\% of the mass in the innermost shell, 48.20\% in the outermost shell and the remaining 0.13\% between 2.50 and 2.625 au. Multiplying Eq.~\eqref{eq:maximin} by $\rho_\star V=5.5394\times10^{20}$ kg gives Eq.~\eqref{eq:masslimit}.

How often would we detect the least favorable profile at the trial mass in Fig.~\ref{fig:coverage}? For $m=8$ the expected signal is $8D/S=0.82$ in units of the fitted noise. Taking this noise scale as the true $\sigma$ and re-estimating $S$ in each trial gives $u^\mathsf{T}y_\perp/S$ a noncentral Student distribution with noncentrality $8D/\sigma$. Only 20.4\% of trials exceed the one-sided 5\% threshold.

\newpage
The shell width matters. Concentrating the same mass between 1.500 and 1.5625 au reduces coverage to 93.4\%. We use Eq.~\eqref{eq:coverage} with the mean and standard deviation of $u^\mathsf{T}y_\perp/\ell$ and the residual signal of the 16-shell fit.

The least detectable distribution depends on how we treat errors shared by several measurements. With both exterior densities free, we estimate the covariance matrix $\widehat C$ of the fitted shell masses, in units of $\rho_\star V$, by grouping the contributions to the fit by asteroid and by week as in Sec.~\ref{sec:tests}. For a given $\widehat C$, the squared signal-to-noise ratio is $m^2 f^\mathsf{T}\widehat C^{-1}f$. Minimizing this quantity puts 35.2\% of the mass in the innermost shell and 64.8\% in the outermost shell. The division is sensitive to a single orbit. If we omit (1139) and repeat the fit, the inner fraction rises to 65.8\%.

This shift in mass between the two edges has little effect on the sensitivity. To see this, we weight the fitted masses by $\widehat C^{-1}f$ at the new minimum and normalize the weights so that the smallest response to a unit mass is one. Using the same $\widehat C$ for both tests, we find that changing the weights reduces the estimated standard error by only 2.2\%.

The orbit and density fits absorb part of the noise before we use the residuals to estimate $\widehat C$. Even for independent Gaussian errors, the expected two-way variance for the original direction is only 83.2\% of its true variance for our sample. We can calculate this fraction directly. For each group we set the entries of $u$ outside that group to zero and project the resulting vector off all fitted columns. Its squared length gives the contribution of that group in units of the true variance. We add the squared lengths for each grouping, multiply each sum by $N/(N-1)$ for $N$ groups, and combine the three sums as in Sec.~\ref{sec:tests}.

We tested the coverage for $m=8$ with all the mass in the innermost shell. We kept the observing times, weights and linearized orbit model fixed. In each of 2,048 trials we drew independent Gaussian errors in the weighted coordinates, repeated the linear fit and estimated $\widehat C$ from the new residuals. For each trial we integrated over the Gaussian errors in the fitted shell masses, which are independent of the residuals.

Equation~\eqref{eq:maximin} gives 95.0\% coverage in this test. Using the two-way estimate of the standard error and a one-sided Gaussian threshold of 1.645 gives 92.9\% coverage for the original direction. Choosing the direction again in each trial gives 91.8\% for the 2,047 trials in which $\widehat C$ was positive definite. The Monte Carlo uncertainty in each of the last two percentages is about 0.05 percentage points. These probabilities apply to the assumed noise model. They do not establish the coverage for the actual Gaia errors. For the mass limit we retain the direction and noise estimate of Eq.~\eqref{eq:maximin}.

\FloatBarrier
\clearpage
\fancyhead[L]{\small\itshape\color{muted}References}
\phantomsection\addcontentsline{toc}{section}{References}
\begingroup
\small\setstretch{1.0}\setlength{\parskip}{0pt}\raggedright
\let\originalbibliography\thebibliography
\renewcommand{\thebibliography}[1]{\originalbibliography{#1}\setlength{\itemsep}{1pt}\setlength{\parsep}{0pt}}
\bibliographystyle{unsrt}
\bibliography{references}
\endgroup
\end{document}